\documentclass[a4paper,fleqn]{cas-dc}

\usepackage[authoryear]{natbib}
\usepackage{amsmath,amssymb}
\usepackage{booktabs,multirow,tabularx}
\usepackage{xcolor}
\graphicspath{{figures/}}
\ExplSyntaxOn
\NewDocumentCommand \PrepareKeywordBox { }
  { \box_gset_wd:Nn \g_stm_key_box { 0pt } }
\cs_new_eq:NN \submission_original_printorcid \printorcid
\RenewDocumentCommand \printorcid { }
  { \seq_if_empty:NF \g_stm_orcid_seq { \submission_original_printorcid } }
\ExplSyntaxOff

\newcommand{\co}{CO$_2$}
\newcommand{\asinh}{\operatorname{asinh}}


\newcommand{\CodecParams}{1{,}794{,}406}
\newcommand{\CompactDev}{8.95}

\newcommand{\DynHours}{7.9}
\newcommand{\DynMem}{5.7}
\newcommand{\FinalColumn}{1.38}

\newcommand{\FinalDev}{2.00}

\newcommand{\FinalIntervalI}{2.33}
\newcommand{\FinalIntervalII}{1.68}

\newcommand{\FinalLayer}{0.64}
\newcommand{\FinalLeadA}{1.42}

\newcommand{\FinalLeadD}{2.50}
\newcommand{\FinalNet}{-0.47}
\newcommand{\FinalP}{0.0129}
\newcommand{\FinalRho}{0.071}

\newcommand{\FinalTotal}{0.53}
\newcommand{\GainCompact}{78}
\newcommand{\GainPCT}{82}
\newcommand{\GainPers}{88}
\newcommand{\HeadHours}{6.7}
\newcommand{\HeadMem}{8.8}
\newcommand{\MemberMax}{2.18}
\newcommand{\MemberMin}{1.83}

\newcommand{\PCTDev}{10.92}

\newcommand{\PCTP}{0.0038}
\newcommand{\PCTRho}{0.028}

\newcommand{\PersDev}{17.23}

\newcommand{\StateMax}{3.32}
\newcommand{\TestColumn}{1.18}
\newcommand{\TestCompact}{9.61}
\newcommand{\TestDev}{1.90}
\newcommand{\TestGainCompact}{80}
\newcommand{\TestGainPCT}{84}
\newcommand{\TestGainPers}{89}

\newcommand{\TestLayer}{0.58}
\newcommand{\TestLeadA}{1.43}

\newcommand{\TestLeadD}{2.32}
\newcommand{\TestMemberMax}{2.25}
\newcommand{\TestMemberMin}{1.71}
\newcommand{\TestNet}{+0.02}
\newcommand{\TestP}{0.0129}
\newcommand{\TestPCT}{12.04}
\newcommand{\TestPCTP}{0.0053}
\newcommand{\TestPCTRho}{0.041}
\newcommand{\TestPers}{17.10}
\newcommand{\TestRho}{0.071}

\newcommand{\TestTotal}{0.38}

\newcommand{\ExampleError}{3.13}
\newcommand{\ChangeErrFinal}{3.1}
\newcommand{\ChangeErrPT}{10.2}
\newcommand{\ForecastSeconds}{0.7}
\newcommand{\ForecastMem}{1.3}

\begin{document}
\let\WriteBookmarks\relax
\def\floatpagepagefraction{1}
\def\textpagefraction{.001}

\shorttitle{Latent world model for between-survey CO$_2$ plume forecasting}
\shortauthors{C. Liang and J. Matsushima}

\title [mode = title]{An autoregressive latent world model for forecasting three-dimensional CO$_2$ storage states between monitoring surveys}

\author[1]{Chaohua Liang}
\cormark[1]
\ead{4532334173@edu.k.u-tokyo.ac.jp}
\credit{Conceptualization, Methodology, Software, Validation, Formal analysis, Investigation, Data curation, Visualization, Writing -- original draft, Writing -- review \& editing}
\affiliation[1]{organization={Graduate School of Frontier Sciences, The University of Tokyo},
            addressline={5-1-5 Kashiwanoha},
            city={Kashiwa},
            state={Chiba},
            postcode={277-8563},
            country={Japan}}

\author[1]{Jun Matsushima}
\ead{jun-matsushima@edu.k.u-tokyo.ac.jp}
\credit{Conceptualization, Methodology, Supervision}

\cortext[1]{Corresponding author}

\begin{abstract}
An autoregressive world model for predicting the multiyear evolution of subsurface CO$_2$ storage systems is developed and evaluated. The proposed framework learns the spatiotemporal dynamics of multiphase flow from physically consistent reservoir simulations, enabling autonomous prediction of evolving subsurface states between two observations without repeatedly solving the governing flow equations. The model is trained on 35 numerical realizations of a geologically layered, Sleipner-inspired CO$_2$ storage system and predicts the evolution of gas saturation, pressure and gas-phase CO$_2$ density on the native 1.99-million-cell simulation grid. Its predictive capability is evaluated against independent numerical simulations, with particular emphasis on long-horizon rollout accuracy and computational efficiency. Over forecast horizons of up to four years, the model maintains low errors in integrated physical quantities. On six held-out realizations, the mean absolute total CO$_2$ inventory error is \TestTotal\%, and the mean cell-wise inventory error is \TestDev\%, compared with \TestPCT\% for persistence plus the training-ensemble tendency. Once trained, the model produces a four-year forecast of the full reservoir state in less than one second on a single GPU, whereas a numerical simulation of the injection period takes hours on a parallel computing node. These results demonstrate the feasibility of learning computationally efficient representations of subsurface flow dynamics from limited simulation data and suggest a promising approach for rapid scenario evaluation and model-based monitoring of geological CO$_2$ storage systems.
\end{abstract}

\PrepareKeywordBox

\maketitle

\section{Introduction}\label{sec:intro}

Carbon capture and storage (CCS) is widely recognized as one of the few options for cutting large \co\ emissions. It relies on the safe, long-term retention of injected \co\ in deep saline formations \citep{bui2018,ringrose2021}. A continuing monitoring of where the injected \co\ resides, how the plume is distributed among reservoir units and how pressure evolves is therefore of great importance. At Sleipner, the longest-running offshore storage project, about one million tonnes of \co\ per year have been injected into the Utsira Sand since 1996. The plume has been monitored mainly by repeated time-lapse seismic surveys \citep{arts2004,chadwick2004,furre2017}, which image a layered plume trapped beneath thin intra-formational shales \citep{chadwick2010,boait2012,cavanagh2014}. These surveys are costly and are acquired years apart, and each gives a static snapshot of the plume \citep{lumley2010}.

However, the reservoir continues to evolve between surveys, and understanding its intermediate states is essential for assessing storage risks, informing operational decisions, and forecasting future \co\ migration. Conventionally, between surveys, the expected evolution of the storage state is obtained from reservoir flow simulation. A full-physics simulator such as OPM Flow \citep{rasmussen2021} resolves multiphase flow on the geological grid. Simulations calibrated to Sleipner monitoring data show that the plume distribution depends strongly on uncertain permeability, shale continuity and anisotropy \citep{singh2010,cavanagh2014,nilsen2017}. Exploring that uncertainty, assimilating new data and updating forecasts after every survey therefore require many simulations. For a grid of a few million cells, each simulation takes hours on a parallel computer. Learned surrogates that predict simulator behaviour at a fraction of this cost are thus attractive for monitoring workflows.

\subsection{Prior work and motivation for this study}\label{sec:prior}

Deep-learning surrogates for subsurface flow and \co\ storage have developed quickly. Early surrogates included convolutional encoder--decoder networks for multiphase flow \citep{mo2019}, conditional generative networks for plume migration in heterogeneous formations \citep{zhong2019} and convolutional predictors trained on radial plume simulations \citep{wen2021}. Neural operators \citep{li2020fno} extended these ideas to multiphase \co\ flow \citep{wen2022}, to high-resolution three-dimensional storage models through nested operators \citep{wen2023} and to large three-dimensional grids through model parallelism \citep{grady2023}. Surrogates have also been embedded in history-matching and data-assimilation workflows, first for dynamic subsurface flow \citep{tang2020,tang2021} and then for commercial-scale storage \citep{tanghw2021}. Further work has coupled flow with geomechanics \citep{tang2022}, covered injection and post-injection periods \citep{yan2022}, and combined surrogates of well and four-dimensional seismic responses in hierarchical history matching \citep{wang2025}.

Most of these surrogates map static geological parameters and injection controls to the full space--time solution from the start of injection. This formulation suits the exploration of geological uncertainty, but it has two costs when the forecast must be updated after each survey. First, a survey cannot enter the surrogate as an input. Monitoring data are used only through history matching: the geological parameters are adjusted until the predicted history matches the data, and the forecast is then regenerated from the start of injection \citep{tang2020,tanghw2021,wang2025}. Ensemble and sampling methods evaluate the surrogate for many parameter sets at every update. Each evaluation reproduces the whole injection history, although only the interval to the next survey is needed, and the updated forecast agrees with the survey only as closely as the parameterized geology allows. Second, when time is treated as an additional dimension of the operator, the network represents every cell at every report time, so its memory grows with both the grid size and the number of report times. At high resolution in three dimensions, such operators have been split into a hierarchy of nested operators on locally refined grids \citep{wen2023} or distributed across up to 512 GPUs \citep{grady2023}.

A forecast between surveys requires less than a full trajectory. At a decision time, the most direct information is the current estimate of the reservoir state, updated at each survey, and the required forecast advances that state only to the next survey. A model that takes this state as its initial condition starts from the survey itself rather than from parameters adjusted to match it. It also computes only the interval to the next survey, one state at a time. This is the setting of a world model, a learned model of a system's dynamics that advances a compact internal state in time and can be rolled out for prediction and planning \citep{ha2018,hafner2025}. Latent-dynamics models of this kind were introduced for control from high-dimensional observations \citep{watter2015}. In reservoir engineering, an embed-to-control model has advanced pressure and saturation fields and well responses under time-varying well controls, but for a single two-dimensional geological model \citep{jin2020}. To our knowledge, it has not been shown whether a latent world model can advance a three-dimensional \co\ storage state across uncertain geology on the native simulation grid.

Three features of CCS make forecasting from a survey state difficult. First, the plume is thin and layered: at Sleipner, \co\ accumulates in sheets a few metres thick beneath shale baffles \citep{chadwick2010,boait2012}. A model that coarsens the vertical grid would merge the layers that determine where the \co\ is stored. Second, in an open saline formation such as the Utsira Sand, pressure and \co\ density change little relative to their depth-dependent values, and a state representation must resolve these small changes. Third, the quantity of interest for storage accounting is the spatial distribution of the \co\ mass, which is a product of saturation, density and pore volume. Small saturation errors at plume margins can therefore produce large errors in where the mass is placed, even when the total mass is predicted correctly. The total inventory alone is thus an insufficient test of a forecast.

For a latent world model of a storage reservoir, two questions follow. The first is whether the forecast stays accurate, by storage-relevant measures, over several years of autoregressive steps. Error can enter through information lost when the state is compressed, through transition errors that accumulate over autoregressive steps \citep{sanchez2020,kochkov2021,lippe2023}, or through poor generalization to unseen geology. Generalization is a particular concern because each simulation is expensive, so a training ensemble holds only tens of realizations with one trajectory each. The second question is how much a learned forecast adds to the survey state itself. Because the forecast starts from a known state, simple references that carry this state forward, unchanged or shifted by the mean change of the training ensemble, are strong and nearly free. A learned model is useful only where it improves on such references.

\subsection{Study objectives and contributions}\label{sec:objectives}

This study develops and evaluates a latent world model for forecasting three-dimensional \co\ storage states between monitoring surveys, and uses it to address these two questions. The training and evaluation data come from an ensemble of open-boundary OPM Flow simulations derived from the Sleipner 2019 Benchmark Model \citep{sleipner2019}. The model starts from a complete simulated state at an assumed survey date, encodes it once and advances the latent state autoregressively without intermediate simulator states. It decodes gas saturation, pressure and gas-phase \co\ density on all 1.99 million cells and 263 layers of the learning window. Isolating the propagation step in this way makes the comparison explicit: every method receives the same initial state and is scored against the same simulated future states. It is noteworthy that calculating the initial state from seismic or other monitoring data is a separate inference problem that is not addressed here.

The main contributions are:
\begin{enumerate}
\item A computationally efficient, survey-anchored world model for forecasting three-dimensional \co\ storage states on the native simulation grid between seismic surveys. The model is designed for inference on a single consumer-grade GPU while preserving all stratigraphic layers. Its geology-conditioned state codec represents pressure and density as anomalies, a time-conditioned latent transition with a multiscale U-Net architecture advances the latent state, and an anchor-based refinement head reuses information from the survey state that is not recovered by the codec.
\item An evaluation based on storage-relevant measures: the spatial, column, layer and total free-phase inventory errors, the allocation of \co\ among sand units, and saturation, pressure and density errors. The comparison with persistence, persistence plus tendency and a compact latent model shows where the proposed architecture improves on these references. After its configuration was fixed on development realizations, the model was evaluated on held-out realizations.
\end{enumerate}

Section~\ref{sec:methods} describes the simulation ensemble, the forecasting task and the model. Section~\ref{sec:results} presents the forecast results. Section~\ref{sec:discussion} discusses their implications for monitoring and their limitations, and Section~\ref{sec:conclusions} concludes.

\section{Methods}\label{sec:methods}

\subsection{Simulation ensemble}\label{sec:ensemble}

\begin{figure*}[t]
\centering
\includegraphics[width=\textwidth]{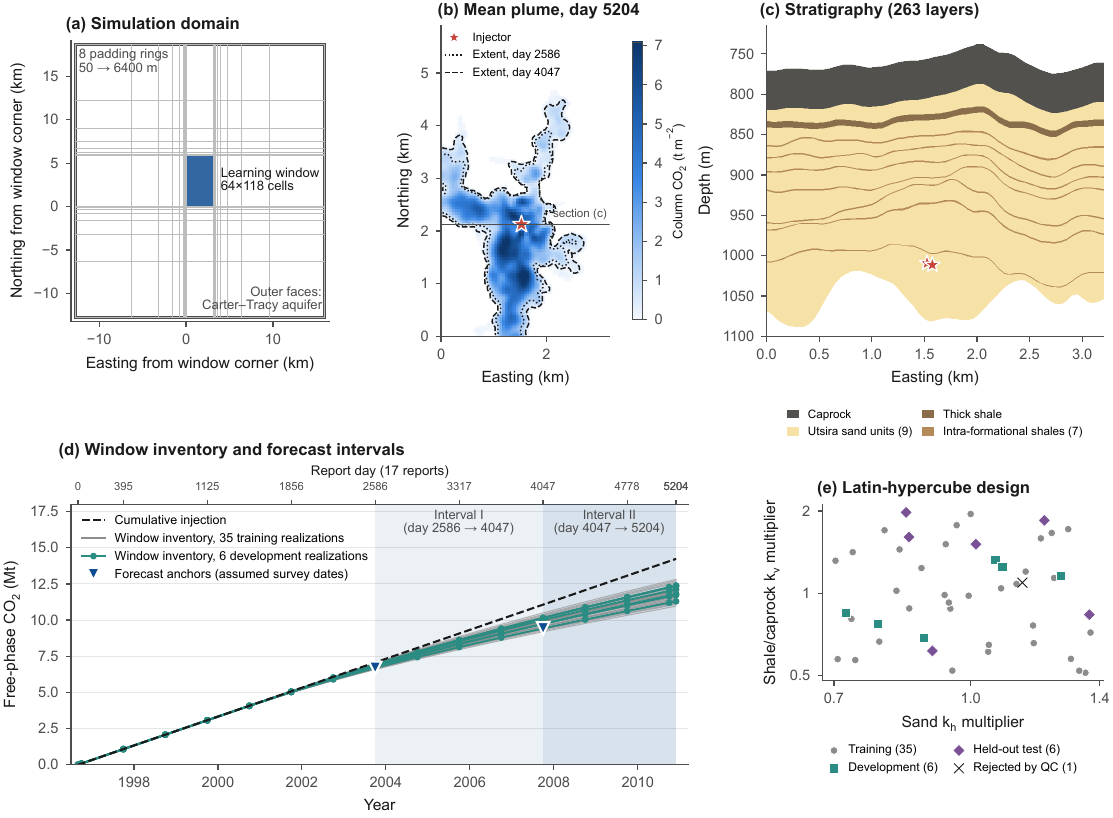}
\caption{Simulation ensemble and forecasting task. (a) Plan view of the simulation domain, to scale: the learning window (blue) is surrounded by eight padding rings whose widths double from 50 to 6400~m, and a water-only Carter--Tracy aquifer acts on the outer lateral faces. (b) Mean free-phase \co\ column inventory of the 35 training realizations at day 5204. Dotted and dashed lines enclose a mean column inventory of 50~kg~m$^{-2}$ at the two forecast anchors. (c) Stratigraphic zones along the east--west section through the injection completions (stars). (d) Free-phase \co\ inside the learning window for the training and development realizations, cumulative injection and the two forecast intervals. Triangles mark the forecast anchors for one development realization. (e) Latin-hypercube design over two of the four perturbed quantities, coloured by data split.}
\label{fig:setting}
\end{figure*}

\paragraph{Geological model and flow simulation} The reservoir description is based on the Sleipner 2019 Benchmark Model \citep{sleipner2019}. The world model operates on a learning window of $64\times118\times263$ cells with 50~m lateral spacing (Table~\ref{tab:setup}). Its 263 vertical layers form 18 geological zones: the caprock, nine Utsira sand units, a thick shale beneath the uppermost sand and seven thin intra-formational shales \citep{chadwick2004,cavanagh2014} (Fig.~\ref{fig:setting}c). Flow is simulated with OPM Flow \citep{rasmussen2021} and its CO2STORE module for \co--brine systems, starting from a brine-filled hydrostatic state. Supercritical \co\ is injected into the deepest sand unit at a constant rate of about 1~Mt~yr$^{-1}$ from 1996 to 2010, an idealized schedule shared by all realizations rather than the historical operational record. Each simulation provides 17 report states (Table~\ref{tab:setup}; settings in Appendix~\ref{app:sim}).

\paragraph{Open lateral boundary} With closed lateral boundaries, the domain pressure would rise steadily during injection, and brine compression rather than \co\ migration would dominate the pressure and density responses. To represent an open saline formation, the window is embedded in eight padding rings of doubling cell width, with a water-only Carter--Tracy aquifer \citep{carter1960} on the outer lateral faces (Fig.~\ref{fig:setting}a, Table~\ref{tab:setup}). Pressure then remains near hydrostatic, and \co\ can migrate laterally out of the window. At day 5204, the window retains 11.3--12.4~Mt of free-phase \co\ in the development realizations, out of 14.2~Mt injected; the remainder has dissolved in brine or migrated into the padding domain (Fig.~\ref{fig:setting}d).

\paragraph{Geological uncertainty and data splits} Four global parameters are varied across realizations with a Latin-hypercube design \citep{mckay1979}: sand horizontal permeability, the sand vertical-to-horizontal permeability ratio, shale and caprock vertical permeability, and sand porosity (Table~\ref{tab:setup}). A smoothed Gaussian random field within each sand unit adds local variations of permeability and porosity. These perturbations define a synthetic forecasting benchmark rather than a history-matched posterior distribution. Forty-eight realizations were generated in three Latin-hypercube blocks and screened for component-mass balance, boundary-cell saturation, property preservation and local sub-connate water saturation (Appendix~\ref{app:qc}). One violated the connate-water threshold and was discarded; the remaining 47 were split into 35 training, six development and six held-out test realizations (Fig.~\ref{fig:setting}e). The world-model configuration was finalized on the development set before its first evaluation on the held-out test set. The test realizations were evaluated in three research rounds: first with an 8{,}000-update compact latent model, then with the final world model, and subsequently in a fixed-model comparison that included the 24{,}000-update compact checkpoint reported here (Section~\ref{sec:metrics}). For consistency across splits, the present report uses the latter compact checkpoint on both development and test sets. This reporting revision was made after those test results were available; it does not constitute a new selection made before test evaluation.

\begin{table*}[t]
\caption{Configuration of the simulation ensemble and the forecasting task. Simulator settings are given in Table~\ref{tab:sim} and the network configuration in Table~\ref{tab:arch}.}
\label{tab:setup}
\begin{tabularx}{\textwidth}{@{}lX@{}}
\toprule
Item & Specification \\
\midrule
Simulation grid & $80\times134\times263$ cells; eight padding rings per lateral side (50--6400~m); Carter--Tracy aquifer on outer lateral faces; closed top and bottom \\
Learning window & $64\times118\times263=1{,}986{,}176$ cells, 50~m lateral spacing, $3.2\times5.9$~km, depth 720--1093~m, 18 geological zones \\
Report states & 17: days 0, 30 and 395, annually thereafter to day 5143, and day 5204 \\
Geological perturbations & Latin hypercube: log-uniform multipliers on sand horizontal permeability (0.7--1.4), sand $k_v/k_h$ (0.5--2.0) and shale and caprock vertical permeability (0.5--2.0); uniform sand porosity offset ($-0.015$ to $+0.015$); Gaussian random field per sand unit (Table~\ref{tab:sim}) \\
Dynamic state & Gas saturation $S_g$ (--), pressure $p$ (bar), gas-phase \co\ density $\rho_g$ (kg~m$^{-3}$) \\
Static inputs & Porosity; $\log k_x$, $\log k_y$, $\log k_z$; depth; reference pore volume; cell volume; zone index (18 zones); pre-injection $p_0$, $\rho_{g,0}$ \\
Controls & Injection rate $Q_n$, step length $\Delta t_n$, time since injection start $t_n$ \\
Realizations & 35 training (20 of them used for the codec, persistence plus tendency and the compact latent model), 6 development, 6 held-out test; one rejected by quality control \\
Forecast intervals & I: day 2586 $\rightarrow$ 4047 (4 steps, 1461 days); II: day 4047 $\rightarrow$ 5204 (4 steps, 1157 days; final step 61 days) \\
Evaluation & 6 realizations $\times$ 2 intervals $\times$ 4 target reports = 48 forecast states per evaluation split \\
\bottomrule
\end{tabularx}
\end{table*}

\subsection{Forecasting task and inventory accounting}\label{sec:task}

Let $\mathbf{x}_t=(S_{g,t},p_t,\rho_{g,t})$ denote the native state at report $t$ and $G$ the static geological description. A forecast starts from the complete simulated state at an anchor report $t_s$, which represents the reservoir state estimated at a monitoring survey. It predicts the subsequent report states up to the next survey anchor from $G$, the pre-injection state $\mathbf{x}_0$ and the prescribed well controls only. Two mature-plume intervals are evaluated, anchored about 7 and 11 years after injection start: Interval~I (days 2586--4047) and Interval~II (days 4047--5204), each covered in four autoregressive steps (Fig.~\ref{fig:setting}d).

Because storage assessment concerns where the injected \co\ resides, forecasts are scored through the free-phase \co\ mass in each native cell $c$,
\begin{equation}
m_{c,t}=V^{\mathrm{p}}_{c}\exp\!\left[c_r\,(p_{c,t}-p_{\mathrm{ref}})\right]S_{g,c,t}\,\rho_{g,c,t},
\label{eq:mass}
\end{equation}
where $V^{\mathrm{p}}_{c}$ is the reference pore volume, $c_r=1.6\times10^{-6}$~bar$^{-1}$ is the rock compressibility and $p_{\mathrm{ref}}=10$~bar. As the world model operates only on the learning window, all inventories refer to free-phase \co\ inside it, $M_t=\sum_c m_{c,t}$; dissolved \co\ is not tracked as a predicted state variable.

\subsection{Survey-anchored latent world model}\label{sec:model}

The world model (Fig.~\ref{fig:framework}a) advances a compressed latent field rather than the 1.99-million-cell native state, so that it can run on a single consumer-grade GPU. A geology-conditioned state codec compresses the state laterally but keeps all 263 layers, because the plume is stored in thin layers. A time-conditioned latent transition advances the latent field under the prescribed controls. An anchor-based refinement head restores fine-scale structure of the anchor that the codec does not reconstruct. The anchor is encoded once, each latent step is decoded to the native grid and refined, and no simulator state enters after the anchor.

\subsubsection{Geology-conditioned state codec}\label{sec:codec}

The encoder $E$ and decoder $D$ share a geological context computed from the standardized static fields and a learned embedding of the zone index (Table~\ref{tab:setup}). A $4\times4$ lateral stride yields a 16-channel latent field on $263\times30\times16$ cells ($K\times J\times I$). Pressure and density are encoded as anomalies relative to each realization's pre-injection state,
\begin{equation}
\widetilde{\mathbf{x}}_t=\big(S_{g,t},\;p_t-p_0,\;\rho_{g,t}-\rho_{g,0}\big),
\label{eq:anomaly}
\end{equation}
and $p_0$ and $\rho_{g,0}$ are added back after decoding. This isolates the small injection-induced changes from the depth-dependent hydrostatic background. The decoder's output activations keep saturation in $[0,1]$ and pressure and density positive by construction, but discrete mass conservation is not enforced. The codec is fitted on a 20-realization subset of the training set (Appendix~\ref{app:arch}).

\subsubsection{Time-conditioned latent transition}\label{sec:transition}

From the encoded anchor $\mathbf{z}_{s}=E(\mathbf{x}_{t_s};G,\mathbf{x}_0)$, the transition advances the latent state over each report step $\Delta t_n=t_{n+1}-t_n$ in residual form, with latent standardization absorbed into $E$ and $D$:
\begin{align}
\mathbf{z}_{n+1}&=\mathbf{z}_n+\frac{\Delta t_n}{365\ \mathrm{d}}\,U_\theta\!\left(\mathbf{z}_n,\,G_L,\,B\,\bar Q_n,\,\mathbf{e}_n\right),\label{eq:transition}\\
\widetilde{\mathbf{x}}_{n+1}&=D(\mathbf{z}_{n+1};G,\mathbf{x}_0).\label{eq:decode}
\end{align}
Scaling the update by the step length makes the map the identity as $\Delta t_n\to 0$ and accommodates unequal steps, such as the 61-day final step of Interval~II. Here $G_L$ is a projection of the codec's geological context, the mask $B$ marks the latent cell containing the injection completions, $\bar Q_n$ is the normalized injection rate and $\mathbf{e}_n$ is a learned embedding of the controls $(\bar Q_n,\Delta t_n,t_n)$. The elapsed time $t_n$ lets the transition represent the gradual change in plume behaviour over the injection lifetime.

\begin{figure*}[t]
\centering
\includegraphics[width=\textwidth]{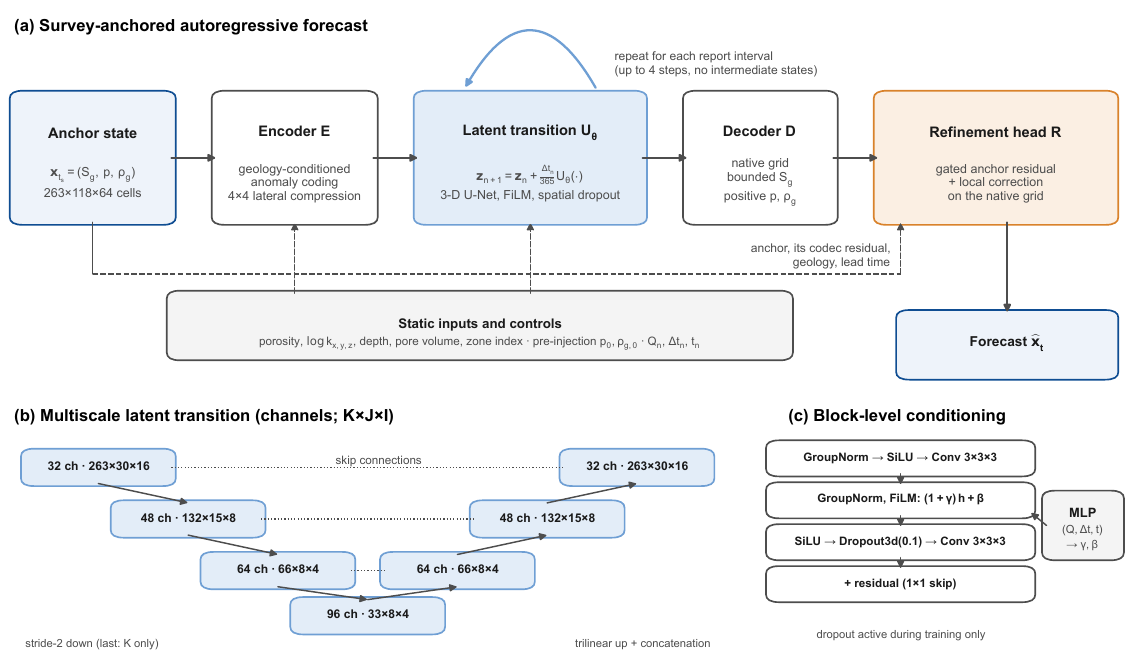}
\caption{Latent world model. (a) The anchor state is encoded once, conditioned on the static geology and the pre-injection state. The latent field is advanced autoregressively by the transition, decoded to the native grid and corrected by the refinement head, which also receives the anchor state, its codec residual and the elapsed time. Later simulated states enter only the training loss and the evaluation. (b) Resolution levels of the latent U-Net. (c) Residual block with FiLM conditioning and spatial dropout.}
\label{fig:framework}
\end{figure*}

The network $U_\theta$ ($\approx 2.4$~M parameters) is a three-dimensional U-Net \citep{ronneberger2015} with four resolution levels (Fig.~\ref{fig:framework}b). At the coarsest level each cell spans roughly 800~m laterally and eight grid layers vertically, which couples the injection interval with the upper sand units within a single step. In every residual block, $\mathbf{e}_n$ modulates the normalized features by feature-wise linear modulation (FiLM; \citealp{perez2018}), and spatial dropout ($p=0.1$; \citealp{srivastava2014,tompson2015}) regularizes a network trained on only 35 trajectories (Fig.~\ref{fig:framework}c). The rollout is strictly Markovian in $\mathbf{z}_n$.

\subsubsection{Anchor-based refinement head}\label{sec:head}

Latent compression attenuates fine-scale features, such as metre-scale high-saturation sheets beneath shale baffles and sharp plume boundaries, which the decoder alone cannot recover. Because much of this structure is already present in the survey anchor $\mathbf{x}_{t_s}$ and evolves slowly over a few years, a lightweight native-resolution refinement head $R_\phi$ ($\approx 0.1$~M parameters) re-injects the uncompressed anchor detail. Let $c(\cdot)$ denote the mapping to the codec's standardized anomaly space, and let $\mathbf{r}_s=c(\mathbf{x}_{t_s})-c\big(D(E(\mathbf{x}_{t_s}))\big)$ be the anchor residual, the part of the anchor state that the codec does not reconstruct. The decoded forecast $\widetilde{\mathbf{x}}_t$ is refined by a gated residual update,
\begin{equation}
c(\widehat{\mathbf{x}}_t)=c(\widetilde{\mathbf{x}}_t)+\sigma(\mathbf{g})\odot\mathbf{r}_s+\mathbf{d},
\label{eq:head}
\end{equation}
where the three-channel gate $\mathbf{g}$ and the local correction $\mathbf{d}$ are predicted by $R_\phi$ from $c(\widetilde{\mathbf{x}}_t)$, $c(\mathbf{x}_{t_s})$, $\mathbf{r}_s$, the static geology and the lead time $t-t_s$. The gate decides, cell by cell, how much anchor detail is carried forward. After inverse standardization, saturation is clipped to $[0,1]$ and pressure and density are constrained to remain positive.

\subsection{Training}\label{sec:training}

The components are trained in sequence (codec, transition, refinement head), each with the preceding ones frozen. The transition is trained on autoregressive windows of $H\in\{1,\dots,4\}$ steps from all 35 training realizations, each starting at a survey anchor or an intermediate report and ending at the end of its interval (Appendix~\ref{app:arch}). Only the starting state is encoded, and the rollout proceeds without teacher forcing \citep[cf.][]{bengio2015}, so that the transition is trained on its own predictions, as in a forecast. The objective combines latent alignment with native-grid accuracy:
\begin{equation}
\mathcal{L}=0.1\big(\mathcal{L}_{z}+\mathcal{L}_{z,\mathrm{plume}}\big)+\frac{1}{H}\sum_{h=1}^{H}\mathcal{L}_{x,h},
\label{eq:loss}
\end{equation}
where $\mathcal{L}_{z}$ and $\mathcal{L}_{z,\mathrm{plume}}$ are latent mean squared errors over the full domain and within the target plume mask, and $\mathcal{L}_{x,h}$ is the native-grid loss at step $h$. Like the codec loss, $\mathcal{L}_{x,h}$ adds low-saturation, column-footprint and total-inventory terms to standardized channel errors, so that plume margins and inventories are targeted directly (Appendix~\ref{app:loss}). The refinement head is trained last, against $\mathcal{L}_{x,h}$ alone. Network configurations, optimizer settings and computing resources are listed in Appendix~\ref{app:arch}. Training uses non-deterministic cuDNN kernels, so repeated runs are not bitwise identical; the results reported here use one trained world-model instance.

\subsection{Reference baselines and evaluation metrics}\label{sec:metrics}

The world model is compared with three reference forecasts initialized from the same anchor state $\mathbf{x}_{t_s}$. \emph{Persistence} holds the anchor state constant. \emph{Persistence plus tendency} (PT) adds the ensemble-mean state change over the forecast interval, taken over the 20-realization training subset,
\begin{equation}
\widehat{\mathbf{x}}^{\mathrm{PT}}_t=\mathbf{x}_{t_s}+\overline{\mathbf{x}}^{\mathrm{train}}_t-\overline{\mathbf{x}}^{\mathrm{train}}_{t_s},
\label{eq:pt}
\end{equation}
with saturation clipped to $[0,1]$. Because all realizations share the same injection rate and open-aquifer boundary support, PT is a strong reference for pressure and density. The \emph{compact latent model} is a lightweight learned baseline ($\approx 26{,}000$ transition parameters) trained with the same autoregressive window schedule and objective on the 20-realization training subset (Appendix~\ref{app:arch}). Its transition checkpoint at 24{,}000 updates (1{,}200 member-epochs) is used for every development and test metric reported here.

Forecast accuracy is measured primarily by the three-dimensional spatial inventory error,
\begin{equation}
\epsilon_{\mathrm{3D}}(t)=\frac{\sum_{c}\lvert\widehat m_{c,t}-m_{c,t}\rvert}{\sum_c m_{c,t}},
\label{eq:err}
\end{equation}
which penalizes misplaced \co\ mass both where it is absent and where it is in excess. Summing the mass errors over columns or layers before taking absolute values gives the column and layer inventory errors, which assess vertically integrated map views and laterally integrated depth profiles:
\begin{align}
\epsilon_{\mathrm{col}}(t)&=\frac{1}{M_t}\sum_{j,i}\Big\lvert\sum_k(\widehat m_{kji,t}-m_{kji,t})\Big\rvert,\\
\epsilon_{\mathrm{layer}}(t)&=\frac{1}{M_t}\sum_{k}\Big\lvert\sum_{j,i}(\widehat m_{kji,t}-m_{kji,t})\Big\rvert.
\end{align}
Domain-wide root-mean-square errors (RMSE) of $S_g$, $p$ and $\rho_g$ and the relative total-inventory error $\lvert\widehat M_t-M_t\rvert/M_t$ complete the evaluation. Summary metrics are unweighted means over the 48 forecast states of each evaluation split. A forecast state is counted as invalid if it contains non-finite values, saturation outside $[0,1]$ or non-positive pressure or density.

\paragraph{Figure and table preparation} Claude (Opus 5.5 and Fable 5.2; Anthropic) and ChatGPT (GPT-6 Astra; OpenAI) were used to assist in writing the code for generating figures and tables.

\section{Results}\label{sec:results}

\subsection{Forecast accuracy between survey anchors}\label{sec:res_forecast}

The world model forecast the spatial inventory several times more accurately than every reference (Table~\ref{tab:benchmark}). Its mean spatial inventory error on the development set is \FinalDev\%, against \PersDev\% for persistence, \PCTDev\% for persistence plus tendency and \CompactDev\% for the compact latent model, which are reductions of \GainPers\%, \GainPCT\% and \GainCompact\%. The column and layer errors are \FinalColumn\% and \FinalLayer\%, and the mean absolute total-inventory error is \FinalTotal\%. Most of the remaining error is therefore local misplacement of \co\ within columns and layers, not a bias in the total. The forecasts underestimate the window inventory slightly (mean signed error \FinalNet\%). None of the 48 development forecasts contains an invalid value, and the same holds for the 160 forecast states of the original training realizations.

\begin{table*}[t]
\caption{Forecast accuracy on the development and held-out test sets (each six realizations $\times$ two intervals $\times$ four target reports). Inventory errors are in percent; the total-inventory error is the mean absolute relative error of $M_t$. The compact latent model was trained on 20 realizations. }
\label{tab:benchmark}
\begin{tabular*}{\tblwidth}{@{\extracolsep{\fill}}lrrrrrrr@{}}
\toprule
Method & Spatial & Column & Layer & Total & $S_g$ RMSE & $p$ RMSE & $\rho_g$ RMSE \\
 & inventory & inventory & inventory & inventory & ($10^{-3}$) & (bar) & (kg~m$^{-3}$) \\
\midrule
\multicolumn{8}{@{}l}{\textit{Development set (6 realizations, 48 states)}} \\
\quad Persistence & 17.23 & 17.23 & 17.23 & 17.23 & 35.99 & 0.0315 & 0.260 \\
\quad Persistence + tendency & 10.92 & 3.78 & 2.38 & 1.69 & 18.67 & 0.0038 & 0.028 \\
\quad Compact latent model & 8.95 & 4.19 & 2.20 & 1.70 & 14.09 & 0.1635 & 0.264 \\
\quad World model & \textbf{2.00} & \textbf{1.38} & \textbf{0.64} & \textbf{0.53} & \textbf{6.01} & \textbf{0.0129} & \textbf{0.071} \\
\addlinespace[3pt]
\multicolumn{8}{@{}l}{\textit{Held-out test set (6 realizations, 48 states)}} \\
\quad Persistence & 17.10 & 17.10 & 17.10 & 17.10 & 34.70 & 0.0313 & 0.262 \\
\quad Persistence + tendency & 12.04 & 3.80 & 2.47 & 1.37 & 20.16 & 0.0053 & 0.041 \\
\quad Compact latent model & 9.61 & 4.35 & 2.72 & 2.07 & 14.27 & 0.1602 & 0.263 \\
\quad World model & \textbf{1.90} & \textbf{1.18} & \textbf{0.58} & \textbf{0.38} & \textbf{5.30} & \textbf{0.0129} & \textbf{0.071} \\
 
\bottomrule
\end{tabular*}
\end{table*}

\begin{figure*}[t]
\centering
\includegraphics[width=\textwidth]{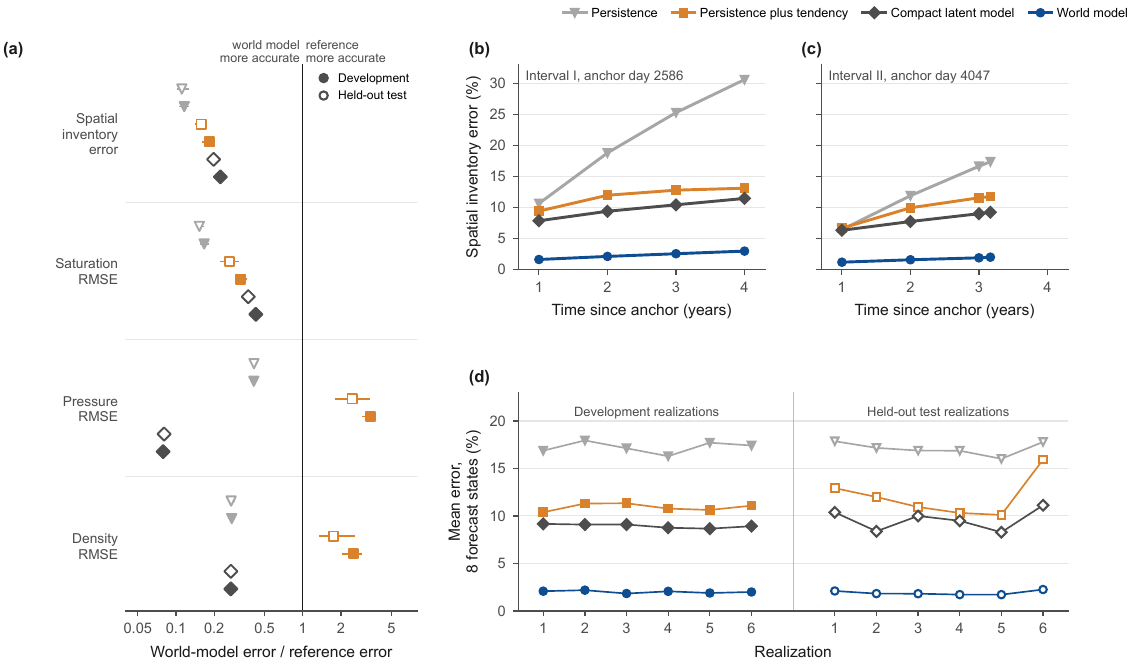}
\caption{Forecast accuracy relative to the references. (a) Error of the world model divided by that of each reference, for the spatial inventory error and the saturation, pressure and density RMSE, on the development (filled) and held-out test (open) realizations; values below one favour the world model. Markers are ratios of means over 48 forecast states, and horizontal bars span the ratios for the six individual realizations. Each learned model uses the same checkpoint on the development and test sets. (b, c) Development spatial inventory error against time since the anchor for the two intervals, averaged over six realizations. (d) Mean error over the eight forecast states of each development (filled) and held-out test (open) realization.}
\label{fig:forecasts}
\end{figure*}

The advantage of the learned forecast depends on the quantity (Fig.~\ref{fig:forecasts}a). For the spatial inventory and for saturation, the world model is more accurate than all three references on both the development and the test realizations, and in every individual realization. For pressure and density, it is more accurate than persistence and the compact latent model but not than persistence plus tendency, which reaches \PCTP~bar and \PCTRho~kg~m$^{-3}$ against \FinalP~bar and \FinalRho~kg~m$^{-3}$ for the world model. Under the open boundary, pressure stays near hydrostatic, so its changes between reports are a few hundredths of a bar and nearly identical across realizations. The mean training tendency captures this common signal almost exactly. The learned forecast therefore adds most where the plume geometry is specific to a realization.

The error of the world model grows slowly with lead time (Fig.~\ref{fig:forecasts}b,c). Persistence error grows almost linearly with elapsed time and reaches about 30\% four years after the first anchor. Persistence plus tendency removes the mean ensemble drift but levels off at 12--13\% in interval~I, because it cannot move \co\ to where a particular geology sends it. The error of the world model grows from \FinalLeadA\% at the first report to \FinalLeadD\% at the fourth (averaged over both intervals), with means of \FinalIntervalI\% for the longer interval~I and \FinalIntervalII\% for interval~II. Across development realizations, the mean error ranges from \MemberMin\% to \MemberMax\% (Fig.~\ref{fig:forecasts}d), and the largest single-state error is \StateMax\%.

\subsection{Spatial structure and vertical allocation}\label{sec:res_spatial}

\begin{figure*}[t]
\centering
\includegraphics[width=\textwidth]{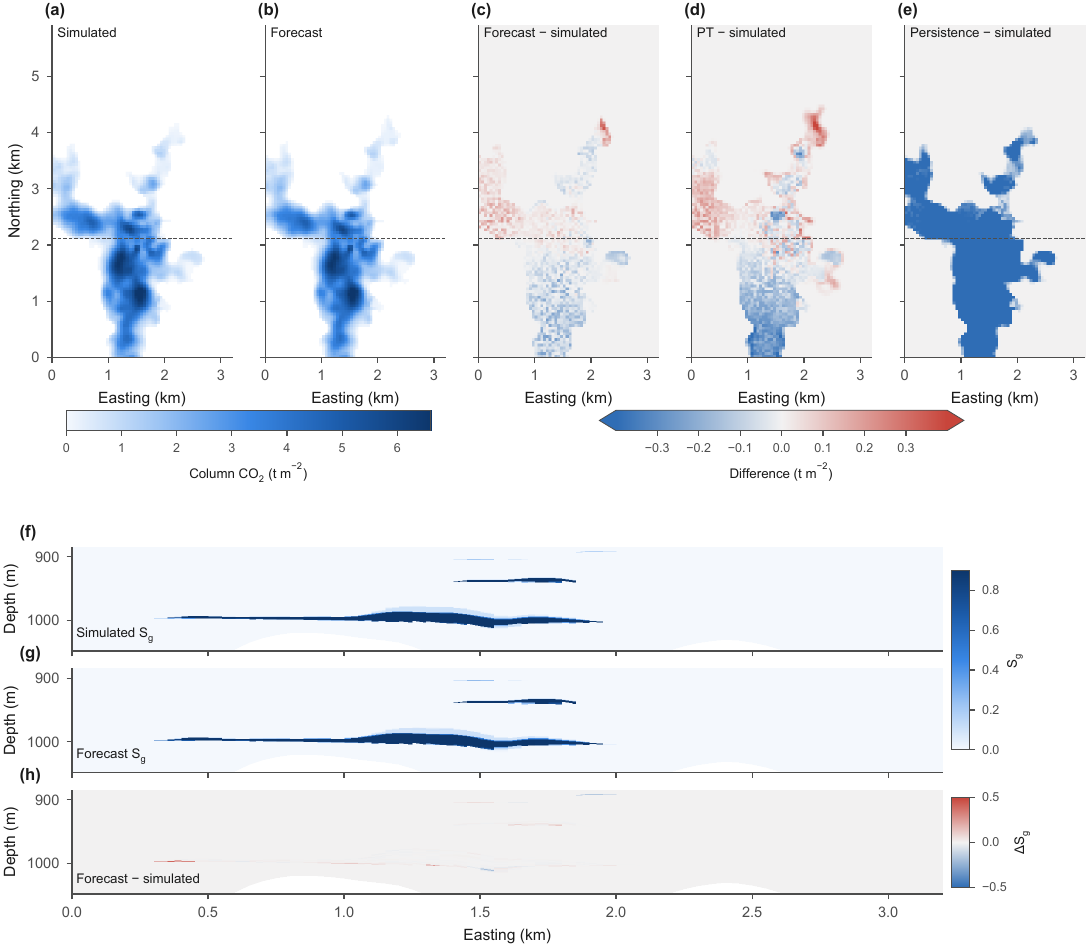}
\caption{Native-grid forecast for one development realization at day 4047, initialized from the simulated state at day 2586 (four steps). (a, b) Simulated and forecast free-phase \co\ column inventory. (c--e) Column-inventory residuals of the forecast, persistence plus tendency (PT) and persistence, on a common scale set by the PT residual; persistence values beyond the scale are clipped. (f--h) Simulated and forecast gas saturation and their difference along the east--west section through the injection completions (dashed line in a--e), shown over the depth range occupied by \co.}
\label{fig:example}
\end{figure*}

\begin{figure*}[t]
\centering
\includegraphics[width=\textwidth]{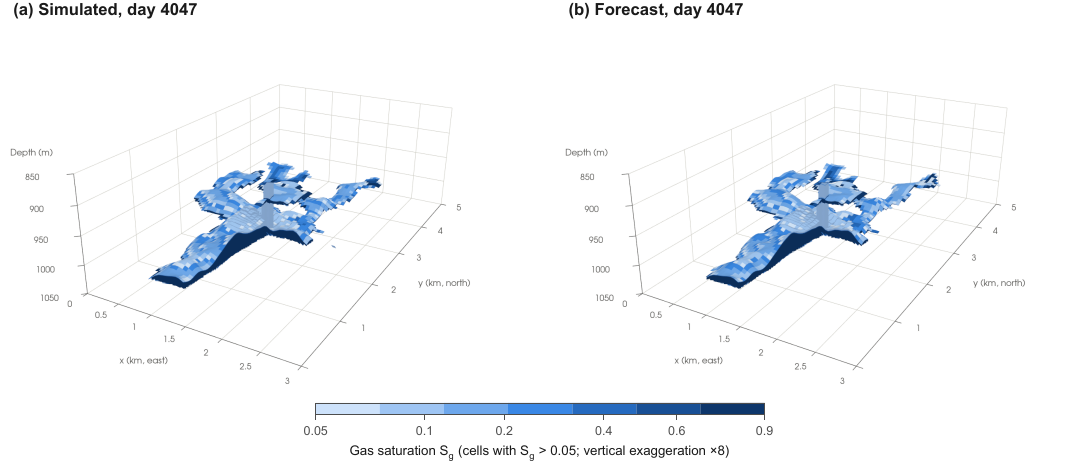}
\caption{Three-dimensional view of the example in Fig.~\ref{fig:example}: (a) simulated and (b) forecast gas saturation at day 4047, shown as native cells with $S_g>0.05$ and with the quarter facing the viewer removed. Colours follow a square-root scale so that the broad low-saturation zone and the thin high-saturation layers are both visible.}
\label{fig:threed}
\end{figure*}

The forecasts reproduce the spatial structure of the plume, not only its integrated inventory. Figure~\ref{fig:example} shows one development realization at day 4047, four steps after the anchor at day 2586. The example was specified before the world model was trained, not chosen for its error. Its spatial inventory error of \ExampleError\% is among the larger state errors because it is the last report of the longer interval. The forecast reproduces the column inventory of the simulated plume, including the northern lobe and the isolated accumulations at its margins (Fig.~\ref{fig:example}a,b). Persistence plus tendency places too much \co\ in the northern part of the plume and too little in the southern part (Fig.~\ref{fig:example}d). The forecast residual has the same pattern at about half the amplitude (Fig.~\ref{fig:example}c), whereas the persistence residual reflects four years of plume growth (Fig.~\ref{fig:example}e). In the vertical section, the forecast keeps the thin high-saturation layers beneath the shales and the low-saturation zone between them (Fig.~\ref{fig:example}f,g). The remaining saturation differences are concentrated at layer edges and plume margins, where saturation changes over a single cell (Fig.~\ref{fig:example}h). Figure~\ref{fig:threed} shows the same state in three dimensions.

\begin{figure*}[t]
\centering
\includegraphics[width=\textwidth]{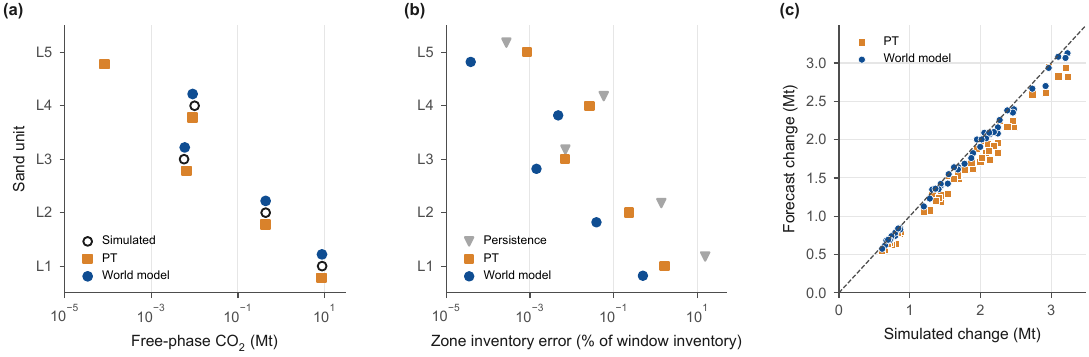}
\caption{Vertical allocation and inventory change. (a) Free-phase \co\ per Utsira sand unit (L1 deepest) in the example state of Fig.~\ref{fig:example} (logarithmic scale). (b) Absolute zone-inventory error, as a percentage of the window inventory, averaged over the 48 development forecast states (logarithmic scale). Units L6--L9 hold no free-phase \co\ in any development state and are omitted. (c) Forecast against simulated change in window inventory between the anchor and each target report; the dashed line is the identity. PT, persistence plus tendency.}
\label{fig:allocation}
\end{figure*}

The allocation of \co\ among the sand units, a central quantity for storage assessment at Sleipner-type sites, is reproduced as well. In this synthetic ensemble most of the free-phase \co\ resides in the lowest sand units, and units L6--L9 hold none. The forecast reproduces the inventory of every unit that contains \co, including those that hold only a small fraction of the total (Fig.~\ref{fig:allocation}a). Averaged over all 48 forecast states, its zone-level error is smaller than that of persistence plus tendency in every such unit (Fig.~\ref{fig:allocation}b). Most of the remaining error lies in the two deepest units, which hold most of the \co. The change in window inventory between anchor and target includes the realization-dependent loss of \co\ across the window boundary. The world model forecasts this change with a mean relative error of \ChangeErrFinal\%, against \ChangeErrPT\% for persistence plus tendency (Fig.~\ref{fig:allocation}c). Persistence plus tendency underestimated this change in every state, and the world model in most states.

\subsection{Held-out test realizations}\label{sec:res_test}

The world model kept its accuracy on the six realizations held out from training. Three came from each of the first two Latin-hypercube blocks (Section~\ref{sec:ensemble}). On their 48 forecast states the world model has a mean spatial inventory error of \TestDev\%, against \TestPCT\% for persistence plus tendency, \TestPers\% for persistence and \TestCompact\% for the compact latent model (Table~\ref{tab:benchmark}). These are reductions of \TestGainPCT\%, \TestGainPers\% and \TestGainCompact\%. The test error is slightly lower than the development error of \FinalDev\%. The realization means range from \TestMemberMin\% to \TestMemberMax\%. In the hardest test realization, persistence plus tendency degrades to about 16\%, but the world model does not (Fig.~\ref{fig:forecasts}d).

The other measures behave as on the development set (Fig.~\ref{fig:forecasts}a). The column, layer and total-inventory errors are \TestColumn\%, \TestLayer\% and \TestTotal\% (mean signed error \TestNet\%). The error grows from \TestLeadA\% at the first forecast report to \TestLeadD\% at the fourth. For pressure and density, persistence plus tendency again remains more accurate (\TestPCTP~bar and \TestPCTRho~kg~m$^{-3}$, against \TestP~bar and \TestRho~kg~m$^{-3}$). None of the test forecasts contains an invalid value.

\subsection{Computational cost}\label{sec:res_cost}

On one RTX 2080 Ti GPU, a complete interval forecast takes \ForecastSeconds~s with a peak memory of \ForecastMem~GB. This covers encoding the anchor, four latent transitions, four native-grid decodings and four refinement steps, and excludes data loading from disk. For comparison, one full OPM Flow simulation of the padded model over 14.25 years took 2.1--6.6~h (mean 3.9~h) on 16 MPI processes of an Intel Xeon Platinum 8168 node. A between-survey simulation restarted from the anchor would cover only part of that period, so the two timings indicate the scale of the difference rather than a like-for-like speed-up. Training the world model took about \DynHours~h for the transition and \HeadHours~h for the head, in addition to the codec and the 47 accepted simulations.

\section{Discussion}\label{sec:discussion}

Within a synthetic Sleipner-based ensemble, this study shows that a learned model can carry a complete three-dimensional storage state across the interval between two surveys on the native grid. From exact survey states, the spatial inventory error of the world model (\FinalDev\% on the development and \TestDev\% on the held-out realizations) was several times smaller than that of references built from the survey state alone, at a cost of less than one second per forecast. The advantage lay in the realization-specific plume geometry; for pressure and density, which evolve almost identically in all realizations, persistence plus tendency remained more accurate. These findings hold for a single structural model, a constant injection rate and exactly known initial states.

\subsection{Advance beyond existing deep-learning surrogates}\label{sec:disc_advance}

Most deep-learning surrogates for \co\ storage predict the whole trajectory from geological parameters and well controls \citep{wen2021,wen2022,wen2023,tang2021,yan2022}, and they use monitoring data only by history-matching those parameters \citep{tang2020,tanghw2021,wang2025}. Here the forecast is instead conditioned on the monitored state, with the geology as an additional input. Given that state, even a reference that adds only the mean ensemble tendency lowers the persistence error from \PersDev\% to \PCTDev\%, and the learned forecast reduced it by a further \GainPCT\% (development) and \TestGainPCT\% (held-out). Parameter-based surrogates were not evaluated on this ensemble, so no ranking against them is implied.

Conditioning on the state also changes how memory scales. At high three-dimensional resolution, space--time operators have required nested, locally refined grids \citep{wen2023} or model parallelism across many GPUs \citep{grady2023}. The world model advances one state at a time in a latent field compressed only laterally, so its memory scales with a single state. On all 263 layers of the 1.99-million-cell window, it needed \ForecastMem~GB at inference and at most \HeadMem~GB in training on one consumer-grade GPU, without coarsening the thin layers in which \co\ accumulates \citep{chadwick2010,boait2012}. This is not a like-for-like comparison, since the cited operators predict whole trajectories of different models.

Learned latent dynamics have previously been applied to two-dimensional reservoir fields of a single geological model \citep{jin2020}; here they are extended to three-dimensional storage states across uncertain geology. The refinement head addresses a loss specific to compressed models. \citet{lippe2023} found that neural PDE solvers tend to neglect low-amplitude spatial frequencies and restored them by iterative refinement. In a compressed latent model, the analogous loss is fine-scale structure such as thin high-saturation sheets beneath shale baffles. Rather than regenerating this structure, the head takes it from the survey state through a learned gate (Eq.~\eqref{eq:head}). Without an ablation, the contributions of codec, transition and head to the accuracy are not separated, and the compact latent model, which differs from the world model in both capacity and training data, does not isolate any single component.

\subsection{Forecast accuracy, generalization and physical interpretation}\label{sec:disc_accuracy}

\paragraph{Error growth} The forecast error grew from \FinalLeadA\% to \FinalLeadD\% over four reports, whereas the persistence error grew almost linearly to about 30\% (Fig.~\ref{fig:forecasts}b,c). Because the four inventory measures of persistence are equal (Table~\ref{tab:benchmark}), its error is one-signed and equals the fraction of the target inventory added after the anchor, \PersDev\% on average. Each step therefore predicts a change that is small relative to the state, which is what the residual transition represents (Eq.~\eqref{eq:transition}). Error accumulation limits long rollouts of learned simulators \citep{sanchez2020,kochkov2021,lippe2023}, but a between-survey forecast needs at most four long steps, and the transition was trained on its own rollouts. These three factors may all contribute to the slow growth; the experiments neither separate them nor test longer survey intervals.

\paragraph{Where the error resides} The column error (\FinalColumn\%) ignores vertical misplacement within a column, and the layer error (\FinalLayer\%) ignores lateral misplacement within a layer. The lower layer error therefore indicates that \co\ is placed in the correct layers more reliably than in the correct columns. A likely reason is that vertical allocation is controlled by the shale baffles, whose geometry is common to all realizations and given as static input, whereas lateral spreading beneath them depends on realization-specific permeability; the finer partition into $64\times118$ columns than into 263 layers may also contribute. The saturation residuals are largest at sharp fronts (Fig.~\ref{fig:example}h), where a one-cell shift moves mass between neighbouring cells. The spatial measure counts such shifts, whereas the integrated measures largely cancel them.

\paragraph{Generalization} Held-out and development errors were close (\TestDev\% and \FinalDev\%), with similar spreads between realizations (\TestMemberMin--\TestMemberMax\% and \MemberMin--\MemberMax\%), although each training realization provides a single trajectory. Two features of the formulation are likely to help. The anchor already encodes the realization-specific plume, so the transition learns how a given plume evolves under a given geology, a more local task than predicting a trajectory from global parameters; and each trajectory yields training windows from several starting reports. The world model did not degrade in the held-out realization where persistence plus tendency rose to about 16\% (Fig.~\ref{fig:forecasts}d), which suggests that it follows departures from the ensemble mean, within the prior ranges (Section~\ref{sec:disc_limits}).

\paragraph{Plume versus pressure} The opposite rankings for the plume and for pressure reflect the physics of the open formation. Free-phase \co\ migrates buoyantly beneath the baffles along paths set by permeability, anisotropy and shale continuity \citep{singh2010,cavanagh2014,nilsen2017}, which differ between realizations. A forecast that adds the same mean change to every realization therefore plateaus at 12--13\% error in Interval~I. Pressure, in contrast, stays near hydrostatic under the lateral aquifer support, and its change of a few hundredths of a bar between reports is set mainly by the common injection rate and boundary. The ensemble-mean tendency thus captures most of it (\PCTP~bar RMSE against \FinalP~bar), and gas density, which varies with pressure along the prescribed temperature profile, behaves alike. A likely but untested contributor on the model side is the loss, which scales each channel by its global state scale, so that pressure errors of this size weigh little against saturation errors (Appendix~\ref{app:loss}). In closed or compartmentalized reservoirs, or under variable injection, pressure would differ more between realizations, and a pressure-weighted loss could then let a learned forecast add value for pressure.

\paragraph{Why the total inventory is insufficient} All realizations receive the same injected mass and differ in window inventory only through dissolution and outflow across the window boundary. Even persistence plus tendency therefore has a mean absolute total-inventory error below 2\%, while its mean spatial error exceeds 10\% (Table~\ref{tab:benchmark}). The spatial inventory error bounds the total-inventory error from above (Eq.~\eqref{eq:err}), because cell errors of opposite sign cancel only in the total. Persistence, with a one-signed error, scores equally on all measures, whereas a forecast that misplaces part of the plume does not. The realization-dependent part of the total is still informative: the world model forecast the change in window inventory, including the boundary outflow, with a mean error of \ChangeErrFinal\% against \ChangeErrPT\% for persistence plus tendency.

\subsection{World models in the CCS monitoring workflow}\label{sec:disc_monitoring}

A latent world model complements rather than replaces reservoir simulation. The simulator supplies the physics, generates the training data and remains the reference outside the training distribution; what changes is the cost structure. Simulating the ensemble and training (about \DynHours~h and \HeadHours~h on one GPU) are one-off costs for a site model, after which each interval forecast costs \ForecastSeconds~s. A simulation restarted at a survey would be shorter than the full runs timed in Section~\ref{sec:res_cost}, but it needs the complete simulator state and model description, and its cost grows with the number of forecasts. The world model thus suits tasks that need many forecasts from similar states, while new settings or operating conditions still require the simulator.

Parameter-based surrogates address a different step of the workflow. In history matching, they estimate the geological parameters that reconcile simulation with seismic and well data \citep{tang2020,tanghw2021,wang2025}, whereas the world model propagates a state estimate under a given geology. A history-matched description could supply the static input $G$ without any change to the formulation, but such geology outside the training ranges was not tested.

Time-lapse seismic surveys image the plume years apart \citep{arts2004,lumley2010,furre2017}, and intermediate states are commonly inferred from flow simulations calibrated to them \citep{chadwick2010,singh2010}. A survey-anchored forecast would supply the expected state at the next survey date, and persistent differences from the new survey that exceed the established forecast error could flag non-conforming behaviour. This requires a rock-physics model to translate forecast saturation and pressure into seismic observables, and a forecast error characterized for seismically derived anchors.

Speed matters most for ensemble methods. Surrogates have accelerated the assimilation of monitoring data into geological parameters for storage \citep{tang2020,tanghw2021}; a world model could instead serve as the forecast step of sequential state estimation. At \ForecastSeconds~s and \ForecastMem~GB per interval forecast, ensembles of hundreds of members could be propagated in minutes on a single consumer-grade GPU, and the spread of errors between realizations gives a first, exact-anchor estimate of the model error that such a scheme would have to represent. None of these uses was demonstrated here.

\subsection{Limitations and pathway to monitoring applications}\label{sec:disc_limits}

Each limitation below bounds a specific claim and points to the test that would resolve it.

\paragraph{Synthetic data} The ensemble shares one structural model, and its perturbations are prescribed rather than conditioned on data. Its plume stays in the lowest sand units and spreads more laterally than at Sleipner, where \co\ reached the uppermost layer within a few years \citep{chadwick2010,furre2017}. The reported accuracy therefore describes how well the model learns this simulator's dynamics, not the field. Reproducing the observed layered plume by capillary-flow modelling requires fractured shale barriers \citep{cavanagh2014}. Ensembles with such barriers would test the model where vertical migration through the baffles dominates, a stronger test of the vertical coupling in the transition.

\paragraph{Idealized anchors} Forecasts start from exact simulated states, whereas a real survey state is estimated from seismic and well data and is uncertain, especially for saturation below seismic detection and for pressure. Because every method starts from the same anchor, the comparison remains a valid test of propagation, but the absolute errors are likely to be optimistic. The refinement head passes the anchor residual into the forecast (Eq.~\eqref{eq:head}) and may transmit anchor errors more directly than the latent transition. Forecasts from anchors inverted from synthetic seismic data with realistic noise would show how the forecast error scales with the anchor error, and training on such anchors could teach the gate to discount unreliable detail.

\paragraph{Fixed injection schedule} All realizations inject at one constant rate, and only the mature-plume period from about seven years after injection start is covered. The rate is a model input but never varied in training. Because elapsed time and cumulative injection are then proportional, the model cannot separate their effects, and its response to rate changes, shut-in, post-injection evolution and earlier anchors, when the plume first breaks through the baffles, is untested. Ensembles spanning these conditions are a prerequisite for using the model to compare operating scenarios.

\paragraph{Physical consistency} Bounded saturation and positive pressure and density hold by construction, and no invalid state occurred, but mass conservation and the flow equations are not enforced. The small inventory errors and the boundary outflow are therefore learned, not guaranteed. Dissolved \co, which contributes to long-term storage security \citep{ringrose2021}, and temperature are not predicted. An inventory-conserving projection with an explicit boundary flux and a dissolved-\co\ variable would make the storage budget explicit.

\paragraph{Generalization} The configuration was chosen on six development realizations. The reported performance is based on one trained world-model instance and does not quantify run-to-run variability. The held-out set samples the same ranges and structure as the training set; its three research uses and the compact-checkpoint reporting revision are described in Section~\ref{sec:ensemble}. Repeated training would bound the variability, and realizations outside the prior ranges, or a closed-boundary variant with more variable pressure, would test extrapolation and the pressure forecast.

These tests differ in consequence. Every monitoring application starts from an estimated state, so the response to uncertain anchors decides whether a survey-anchored forecast is useful at all, and it should come first. Tests across operations and geology would then define where the model applies without retraining, and a comparison with Sleipner observations through a rock-physics model would finally test it against the field.

\section{Conclusions}\label{sec:conclusions}

This study developed and evaluated a survey-anchored latent world model that forecasts the three-dimensional state of a \co\ storage reservoir between monitoring surveys. Trained on open-boundary OPM Flow simulations derived from the Sleipner 2019 Benchmark Model, the model starts from the complete state at an assumed survey date and predicts gas saturation, pressure and gas-phase \co\ density on all 1.99 million cells and 263 layers of the learning window, without intermediate simulator states. It is important to distinguish the propagation step demonstrated here from the estimation of the survey state: the model advances a given reservoir state to the next survey, whereas inferring that state from seismic and well data is a separate inverse problem. The strength of this formulation is that each forecast starts from the survey state itself, rather than from geological parameters adjusted to match it, and computes only the interval to the next survey. All quantitative findings refer to a synthetic ensemble with one structural model, constant injection and exact initial states.

The world model forecasts where the injected \co\ resides several times more accurately than references that carry the survey state forward. Over two mature-plume intervals of up to four years, its mean spatial inventory error on six development realizations is \FinalDev\%, against \PCTDev\% for persistence plus tendency, \PersDev\% for persistence and \CompactDev\% for a compact latent model. On six held-out realizations, its error is \TestDev\% (persistence plus tendency \TestPCT\%). For the spatial inventory and for saturation, the model is more accurate than all three references in every development and held-out realization, and its error grows only from \FinalLeadA\% at the first forecast report to \FinalLeadD\% at the fourth. The gain is specific to the realization-dependent plume geometry: for the nearly uniform pressure and density response of the open formation, persistence plus tendency remains more accurate.

The forecasts also preserve the storage-relevant structure of the plume. They retain the vertical allocation of \co\ (layer inventory error \FinalLayer\%), including the thin high-saturation layers beneath the intra-formational shales, and forecast the inventory of every sand unit that contains \co\ more accurately than persistence plus tendency. The change in window inventory between the anchor and each target report, which includes the realization-dependent loss of \co\ across the window boundary, is forecast with a mean error of \ChangeErrFinal\% (persistence plus tendency \ChangeErrPT\%). The mean absolute total-inventory error is \FinalTotal\% on the development set and \TestTotal\% on the held-out test set. No forecast state contains an invalid value. Because the mean total-inventory error is several times smaller than the mean spatial inventory error, a forecast scored by total inventory alone would appear more accurate than it is at the scale where \co\ is placed. Storage forecasts should therefore be judged with spatial measures, such as the spatial, column, layer and sand-unit inventory errors used here.

The survey-anchored design also makes native-grid forecasting computationally light. With the state compressed laterally, all layers kept and fine-scale detail restored from the anchor, a complete interval forecast takes \ForecastSeconds~s and \ForecastMem~GB of memory on a single consumer-grade GPU, whereas one full simulation of the padded model took 2.1--6.6~h on 16 MPI processes. The timings are not a like-for-like speed-up, because a simulation restarted at the survey would cover only part of that period, but they indicate the scale of the difference. Training required about \DynHours~h for the transition and \HeadHours~h for the refinement head, in addition to the codec and the simulations. Representation, dynamics and refinement are separate components that can be tested and improved independently, although a new codec defines a new latent space and requires the transition and head to be retrained.

Taken together, these results show that, within the prior geological ranges of a synthetic Sleipner-based ensemble, a latent world model trained on 35 simulated realizations can advance a three-dimensional \co\ storage state from one survey to the next on the native grid in less than a second, accurately by storage-relevant measures. Its value lies in the realization-specific plume geometry, which references that carry the survey state forward cannot represent. The approach complements, rather than replaces, the parameter-based surrogates used in history matching: those surrogates update the geological description from monitoring data, whereas the world model propagates the reservoir state estimated at a survey.

The limitations are discussed in Section~\ref{sec:disc_limits}; the most consequential are the exact initial states and the single structural model and injection schedule. The recommended path forward is (i) forecasting from anchors estimated from synthetic seismic data with realistic uncertainty, to quantify how forecast error grows with anchor error; (ii) training and testing on ensembles with varied injection schedules, structural models and boundary conditions; and (iii) replacing part of what the model now learns from data with physical constraints, such as a projection that conserves the window's inventory budget with an explicit boundary flux.

Within a storage-monitoring cycle, a survey-anchored world model could provide the forecast between seismic surveys. After each survey, it could advance the updated state estimate to the next survey date in less than a second, giving an expected plume geometry, sand-unit inventory and pressure field against which the next survey is compared. Persistent deviations from this expectation could then serve as evidence in conformance assessment. Its low cost would also allow an ensemble of state estimates to be propagated between surveys, for example in data assimilation.

\begingroup
\setlength{\emergencystretch}{1em}
\printcredits
\par\endgroup

\section*{Declaration of competing interest}
The authors declare that they have no known competing financial interests or personal relationships that could have influenced the work reported in this paper.

\section*{Data and code availability}
The geological model was derived from the Sleipner 2019 Benchmark Model \citep{sleipner2019}, which is publicly available from CO2DataShare (\url{https://doi.org/10.11582/2020.00004}) under the Sleipner CO$_2$ Reference Dataset License. All reservoir states used for training, development and testing were simulated with OPM Flow 2026.04 \citep{rasmussen2021}, an open-source simulator available at \url{https://opm-project.org}. Section~\ref{sec:ensemble} and Appendix~\ref{app:sim} describe how the realizations were constructed, simulated and screened.

The source code, trained model checkpoints, simulation metadata and the numerical records underlying all figures and tables will be released on Zenodo (DOI: 10.5281/zenodo.24133746) upon publication of the article. The simulation metadata include the design parameters and random seed of every realization. The authors' contributions will be released under the MIT License, and material derived from the benchmark model remains subject to the Sleipner CO$_2$ Reference Dataset License.

The simulated states themselves (47 realizations, about 22~GB) are not deposited in a public repository. The figures and tables can be reproduced from the archived records, whereas retraining the models or re-evaluating them on the native grid requires the ensemble to be simulated again following the description above.

\section*{Declaration of generative AI and AI-assisted technologies in the manuscript preparation process}
During the preparation of this work, the authors used Claude (Opus 5.5 and Fable 5.2; Anthropic) and ChatGPT (GPT-6 Astra; OpenAI) to improve the language and readability of the manuscript and to assist in writing code for generating figures and tables. After using these tools, the authors reviewed and edited the content as needed and take full responsibility for the content of the published article.

\section*{Funding}
This research did not receive any specific grant from funding agencies in the public, commercial, or not-for-profit sectors.

\appendix
\counterwithin{table}{section}
\counterwithin{equation}{section}
\section{Simulation settings and acceptance criteria}\label{app:sim}

Table~\ref{tab:sim} lists the simulator settings shared by all realizations. Grid dimensions, report times and the ranges of the global perturbations are given in Table~\ref{tab:setup}. The reservoir-engineering units used here have the following SI equivalents: $1~\mathrm{bar}=10^5~\mathrm{Pa}$ and $1~\mathrm{mD}\approx9.869233\times10^{-16}~\mathrm{m}^2$; $1~\mathrm{Mt}=10^9~\mathrm{kg}$.

\begin{table}[pos=htbp]
\caption{Simulation settings shared by all realizations.}
\label{tab:sim}
\begin{tabularx}{\linewidth}{@{}lX@{}}
\toprule
Item & Setting \\
\midrule
Simulator & OPM Flow 2026.04, CO2STORE module for \co--brine systems \\
Initial state & Brine-filled and hydrostatic; 88.0~bar at a datum depth of 863~m \\
Temperature & Prescribed profile, 32.7~$^\circ$C at 800~m and 41.0~$^\circ$C at 1000~m \\
Salinity & 0.7~mol~kg$^{-1}$ \\
Injection & Supercritical \co\ through two completions in the deepest sand unit, one-based $(I,J,K)$ cells $(31,43,214)$ and $(32,43,214)$; constant $2.735\times10^{6}$~kg~day$^{-1}$ (about 1~Mt~yr$^{-1}$) from 1 September 1996 to 1 December 2010 \\
Padding rings & Eight per lateral side, cell widths doubling from 50 to 6400~m (12.75~km per side); stratigraphic layers extended with edge-replicated petrophysical properties \\
Lateral aquifer & Water-only Carter--Tracy aquifer on the outer lateral faces: permeability 2000~mD, porosity 0.36, total compressibility $4.6\times10^{-5}$~bar$^{-1}$, thickness 200~m, equivalent radius 16.94~km \\
Random field & Smoothed Gaussian random field $f$ in each sand unit (filter widths of three cells vertically and four laterally), standardized per unit and clipped at $\pm2.5$; permeability multiplied by $\exp(0.25f)$, $0.004f$ added to porosity \\
\bottomrule
\end{tabularx}
\end{table}

\subsection{Acceptance criteria}\label{app:qc}

All simulations were screened before inclusion in the dataset. The criteria were fixed for all realizations before any learning experiment. Some of them had been revised after the first simulations, as described below.

\paragraph{Component accounting} The final ratio of simulated gas-component inventory to injected mass must be at least 0.9995. The absolute gas-component deficit may not grow by more than $10^{-4}$ of the injected mass between 2003 and the final report. Relative water-balance closure must be within $10^{-3}$, and summary and field inventories must agree to within $10^{-3}$. The original criterion bounded the change of the inventory ratio itself. It was replaced because it could not distinguish a shrinking numerical start-up deficit from a continuing loss.

\paragraph{Boundary behaviour} In the outermost padding ring, gas saturation must not exceed $10^{-3}$ and water saturation must stay at or above 0.99 at every report, with no renewed gas-loss signature after gas first appears there. The original criterion required outer-face gas saturation below $10^{-6}$. It was relaxed to admit trace gas in cells that remain almost entirely brine-filled.

\paragraph{Local saturation} At most five interior cells per report may fall below the connate water saturation, with a total deficit below connate of at most 10~m$^3$ at reservoir conditions. No aquifer-connected cell may fall below connate saturation.

Under these criteria, 47 of the 48 simulations were accepted. The rejected realization had a sub-connate deficit of 16.7~m$^3$, and it was excluded without replacement. Across the accepted realizations, the final inventory ratio lies between 0.99952 and 1.00005. The maximum gas saturation in the outer ring is $2.7\times10^{-5}$, and the minimum water saturation there is 0.99997. At most three interior cells per report fall below connate saturation, with a maximum deficit of 2.4~m$^3$. The maximum bottom-hole pressure is 106--108~bar. The fraction of the \co\ found outside the learning window at the final report ranges from 0.10 to 0.23. This lateral migration is one reason why the window inventory differs from the injected mass.

\section{Network architecture and training settings}\label{app:arch}

Table~\ref{tab:arch} gives the configuration and training settings of the world model and the compact latent model; Fig.~\ref{fig:framework}b,c shows the transition network. The encoder and decoder of the codec are built from residual blocks \citep{he2016} with group normalization \citep{wu2018} and SiLU activations. The transition is optimized with Adam \citep{kingma2015}. Its control embedding $\mathbf{e}_n$ is produced by a two-layer perceptron from the dimensionless controls $(\bar Q_n,\ \Delta t_n/342\ \mathrm{d},\ t_n/5204\ \mathrm{d})$. Here $\bar Q_n$ is the injection rate divided by its root-mean-square training value ($2.735\times10^{6}$~kg~day$^{-1}$), the step length is scaled by its root-mean-square training value and the elapsed time by the simulation duration.

\begin{table*}[t]
\caption{Network configuration and training settings.}
\label{tab:arch}
\begin{tabularx}{\textwidth}{@{}lX@{}}
\toprule
Component & Configuration \\
\midrule
\multicolumn{2}{@{}l}{\textit{State codec} (\CodecParams\ parameters)} \\
\quad Geological context & Seven standardized static fields and a learned two-channel embedding of the zone index; strided $(1,4,4)$ convolution and pointwise convolution to 64 channels \\
\quad Encoder $E$ & Downsampling of the anomaly state (Eq.~\ref{eq:anomaly}) with the same lateral stride, addition of the geological context, four residual blocks (each two $3\times3\times3$ convolutions), pointwise projection to 16 channels; $J$ padded from 118 to 120 \\
\quad Latent field & $16\times263\times30\times16$ (channels $\times K\times J\times I$) \\
\quad Decoder $D$ & Mirrors $E$ and reconstructs the $4\times4$ lateral sub-cells of each latent column; output activations $\tanh(\max(0,a))$ for $S_g$ and scaled softplus for $p$ and $\rho_g$ \\
\quad Training & Codec and normalization statistics fitted on 20 training realizations (all 17 reports) before the other 15 were simulated, and not refitted afterwards; 30{,}000 updates in total following a single-realization warm-up phase; loss of Appendix~\ref{app:loss}; frozen afterwards \\
\addlinespace[3pt]
\multicolumn{2}{@{}l}{\textit{Latent transition} $U_\theta$ (2{,}414{,}128 parameters)} \\
\quad Architecture & Widths 32/48/64/96; two stride-two convolutions from $(263,30,16)$ to $(132,15,8)$ and $(66,8,4)$, then a vertical-only stride-two convolution to a $(33,8,4)$ bottleneck; one residual block per scale (two at the bottleneck); trilinear upsampling with skip concatenation \\
\quad Conditioning & $G_L$: 16-channel pointwise projection of the geological context; injection mask $B$ scaled by $\bar Q_n$; $\mathbf{e}_n$ applied by FiLM, $h\mapsto(1+\gamma)h+\beta$, to the normalized features of every block \\
\quad Regularization & Spatial dropout ($p=0.1$) before the second convolution of each block \\
\quad Windows & One per training realization and epoch; with probability 0.5 starting at a survey anchor (day 2586 or 4047), otherwise at an intermediate report; running to the end of that interval \\
\quad Training & 35 training realizations; 1200 epochs (42{,}000 window updates, batch size one); $(\beta_1,\beta_2)=(0.9,0.999)$; gradient-norm clipping at 1.0; cosine learning rate $10^{-4}\rightarrow10^{-5}$; \DynHours~h, peak memory \DynMem~GB \\
\addlinespace[3pt]
\multicolumn{2}{@{}l}{\textit{Refinement head} $R_\phi$ (104{,}982 parameters)} \\
\quad Architecture & Native resolution; $3\times3\times3$ input layer of width 24, three residual blocks, zero-initialized pointwise output layer \\
\quad Inputs & $c(\widetilde{\mathbf{x}}_t)$, $c(\mathbf{x}_{t_s})$, $\mathbf{r}_s$, standardized static geology, normalized lead time $(t-t_s)/4\ \mathrm{yr}$ \\
\quad Training & Codec and transition frozen; 12{,}000 window updates; cosine learning rate $10^{-3}\rightarrow10^{-4}$; native-grid loss only; \HeadHours~h, peak memory \HeadMem~GB \\
\addlinespace[3pt]
\multicolumn{2}{@{}l}{\textit{Compact latent model}} \\
\quad Configuration & Codec width 16, eight latent channels; $\approx 26{,}000$ transition parameters; same autoregressive window schedule and objective, 20-realization training subset; 24{,}000 transition updates (1{,}200 epochs), same checkpoint on both evaluation splits \\
\addlinespace[3pt]
Hardware & One NVIDIA GeForce RTX 2080 Ti GPU, float32 precision \\
\bottomrule
\end{tabularx}
\end{table*}

\section{Loss definitions}\label{app:loss}

Let $N$ be the number of native cells and $s_q$ the global training scale of channel $q\in\{S_g,p,\rho_g\}$. For one predicted state, the native loss in Eq.~\eqref{eq:loss} is
\begin{align}
\mathcal{L}_x={}&\sum_q\frac{1}{N}\sum_c\left(\frac{\widehat x_{q,c}-x_{q,c}}{s_q}\right)^2\notag\\
&{}+\mathcal{L}_{\mathrm{low}}+\mathcal{L}_{\mathrm{foot}}+\mathcal{L}_{\mathrm{mass}},\\
\mathcal{L}_{\mathrm{low}}={}&\frac{1}{N}\sum_c\Big[\asinh\!\big(\widehat S_{g,c}/0.01\big)\notag\\
&\qquad{}-\asinh\!\big(S_{g,c}/0.01\big)\Big]^2,\\
\mathcal{L}_{\mathrm{mass}}={}&\left[\frac{\widehat M-M}{\max(M,\,0.01M_*)}\right]^2,
\end{align}
where $M_*$ is the mean window inventory of the training realizations at the final report. For each horizontal column, let $f_{ji}=\max_k S_{g,kji}$ and $\psi(f)=f/(f+0.01)$. Then
\begin{equation}
\mathcal{L}_{\mathrm{foot}}=\frac{1}{N_{IJ}}\sum_{j,i}\big[\psi(\widehat f_{ji})-\psi(f_{ji})\big]^2,
\end{equation}
with $N_{IJ}$ the number of columns. The four native terms have unit weight. The channel scales $s_q$ are the global state scales even though pressure and density are encoded as anomalies, so the native loss is dominated by saturation. The refinement head is trained with the same native loss and has no latent terms. During codec training the mass term uses the fixed denominator $M_*$, and the low-saturation and footprint terms are introduced in stages of the curriculum.

The latent terms are mean squared errors of the standardized latent field. $\mathcal{L}_{z}$ averages over all channels, latent cells and predicted reports. $\mathcal{L}_{z,\mathrm{plume}}$ averages over the latent cells covered by the target plume, obtained by max-pooling the target mask $S_g>0.01$ to the latent grid; the count of selected cells is clamped below at one. The plume mask is used only in the loss.

\section*{Acknowledgements}
The authors acknowledge the Sleipner Group, including Equinor and its partners, for making the Sleipner 2019 Benchmark Model available through CO2DataShare under the Sleipner CO$_2$ Reference Dataset License \citep{sleipner2019}. The geological model used to construct the simulation ensemble in this study was derived from this benchmark model.

\bibliographystyle{cas-model2-names}
\bibliography{references}

\end{document}